# On the momentum and energy of a solitary wave

Sergei Sokolov

*Polytecnik institute, Surgut State University, Russia*

Email: sokolovsb@list.ru

**Abstract**

An alternative physical formulation is proposed for evaluating the momentum and energy of a solitary wave. The proposed approach is based on the work performed during wave generation. Within this framework, the solitary wave is treated as having a finite length determined by its generation time. The analysis is based on the principle of energy localization. A method for identifying the localization region is proposed based on the physical principle of minimum energy in a system at stable equilibrium. On the basis of the classical experiments on solitary waves, it is shown that the energy localization region occupies the entire fluid volume extending from the disturbed free surface to the channel bottom. It is further demonstrated that the correct identification of this region is essential for evaluating the energy characteristics of the wave. It is shown that the energy flow can be represented as a sequence of wave elements, for which the momentum and energy are derived. This makes it possible to obtain expressions for the momentum and total energy of the solitary wave. The relationship between the obtained expressions and the classical results is established. It is also shown that the potential energy admits two equivalent representations associated with different fluid volumes.

## 1. Introduction

More than fifty years ago, Longuet-Higgins (1974) published a seminal paper in which expressions for the momentum and energy of a solitary wave were derived and evaluated. This work became the basis for a series of subsequent studies (Longuet-Higgins and Fenton 1974; Byatt-Smith and Longuet-Higgins 1976) and has been widely cited in the literature. The present paper revisits the same problem from a different perspective. Its objective is to re-evaluate the momentum and energy of a solitary wave using an alternative physical interpretation of the wave domain. As a consequence, some expressions and relationships between the wave characteristics are refined, whereas others differ substantially from the classical results.

The present work is based on the concept of energy localization originally proposed by Umov (1874). In his classical theory, the localization and transport of energy in a continuous medium are treated as a subject of analysis in their own right. This approach is applied here to the evaluation of the momentum and energy of a solitary wave.

In the original study by Longuet-Higgins, a solitary wave propagating in a horizontal channel of infinite length and constant width was considered. The wave, of amplitude $a$, propagates with a constant velocity $c$ in water of uniform depth $h$ (Fig 1).

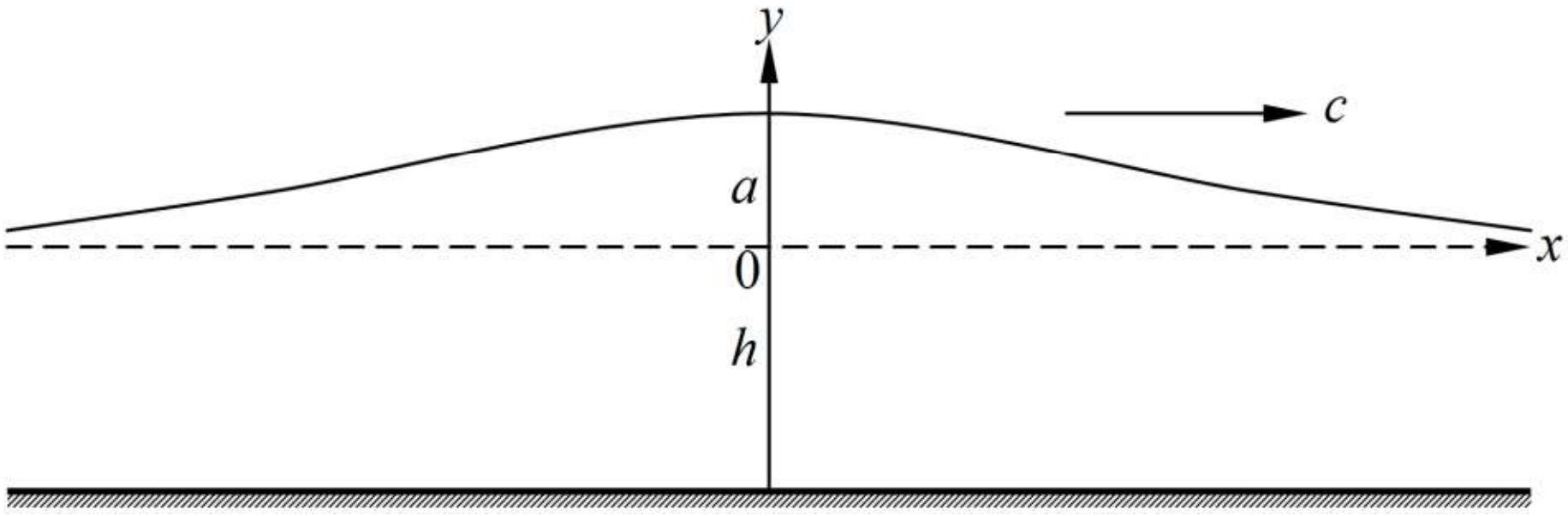

Fig. 1. Notation and coordinate for the solitary wave (reproduced from original drawing)

Longuet-Higgins presented the following expressions for the momentum and energy of the solitary wave:

the total momentum

$$I = \int\limits_{-\infty}^{\infty} \int\limits_{-h}^{\eta} u \mathrm{d}y \mathrm{d}x \ , \tag{1}$$

the kinetic energy

$$T = \int\limits_{-\infty}^{\infty} \int\limits_{-h}^{\eta} \frac{1}{2} \left( u^2 + \upsilon^2 \right) \mathrm{d}y \mathrm{d}x \ , \tag{2}$$

the potential energy

$$V = \int\limits_{-\infty}^{\infty} \frac{1}{2} g \eta^2 \mathrm{d}x . \tag{3}$$

Here, $\eta$ is the free-surface elevation, $u$ and $\upsilon$ are the horizontal and vertical components of the fluid velocity, respectively, and $g$ is the acceleration due to gravity. The profile of the solitary wave is described by the function $\eta = f(x)$, which is assumed to be known. The wave profile extends theoretically over the entire infinite length of the channel, with $\eta \to 0$ as $x \to \pm\infty$.

It should be noted that $I$, $T$, and $V$ are not expressed in their physical dimensions. Instead, they represent the momentum and energy per unit mass of water and per unit channel width, i.e. they are normalized by $\rho B$, where $\rho$ is the water density and $B$ is the channel width. This point is essential for the interpretation of the results presented below.

In the present work, the momentum, kinetic energy, and potential energy are considered in their physical dimensions. To distinguish them from the normalized quantities introduced by Longuet-Higgins, the symbols $P$, $K$, and $U$ will be used throughout the paper instead of $I$, $T$, and $V$.

It follows from these expressions that the momentum and energy are evaluated over different fluid domains. The potential energy is associated with the elevated water volume and represent, respectively, its gravitational potential energy relative to the undisturbed free surface. In contrast, the momentum and kinetic energy are evaluated over the entire water volume in the channel rather than over the elevated region alone. The original paper does not discuss the physical basis for this distinction. As a consequence, subsequent manipulations involving these quantities require particular care in their physical interpretation.

In the present work, the momentum and energy of a solitary wave are evaluated from the work required for its generation. It is assumed that the wave is generated by the displacement of a vertical plate, corresponding to one of the methods used by Russell (1845) in his original experiments. This wave-generation method provides an unambiguous basis for evaluating the wave momentum and energy.

In addition, the solitary wave is considered to have a finite length $l$, determined by the wave velocity $c$ and the time during which the wave is generated, i.e. the duration of the plate displacement. For an incompressible fluid, the volume of the wave disturbance must be equal to the volume of water displaced by the plate. Accordingly, the wave profile is represented by the function $\eta=\varphi(x)$ over the finite interval $-l/2 \leq x \leq l/2$. Replacing the asymptotic wave profile extending over an infinite channel by a finite-length profile is not essential for the proposed method, but provides a more accurate and physically consistent representation, as will be demonstrated below. The subsequent analysis therefore depends only on the existence of a finite wave domain and does not require an explicit expression for $\varphi(x)$.

Since the evaluation of the wave momentum and energy depends on the localization of mechanical energy, the following sections first examines the localization of energy and the corresponding structure of the solitary wave.

## 2. Energy localization

The proposed approach is based on the localization of mechanical energy within the wave.

In the early studies of Wien (1892) and Mie (1899), energy localization was considered only in a formal sense and remained insufficiently defined, being inferred solely from the equations of hydrodynamics. In the case of a solitary wave, however, the localization of energy can be identified in a simple and physically transparent manner.

According to the definition adopted in classical mechanics, the mechanical energy of a physical system is zero when the system, for example, the water in a channel, is at rest and in stable equilibrium. From this point of view, the water possesses no mechanical energy, and the energy density $e$ is therefore zero at every point in the fluid. Any departure from the equilibrium state implies the appearance of mechanical energy and, consequently, its localization. Under these conditions, mechanical energy can arise only through the action of an external force performing work on the fluid. This process is illustrated by the deformation of the water on both sides of the wavemaker following its displacement (Fig.2a). On one side, the water level rises, while on the other it falls. In addition, the water acquires a translational velocity $u$ along the channel. The deformation and motion of the fluid serve as observable indicators of the localized mechanical energy. They correspond to the potential and kinetic components of the mechanical energy, respectively.

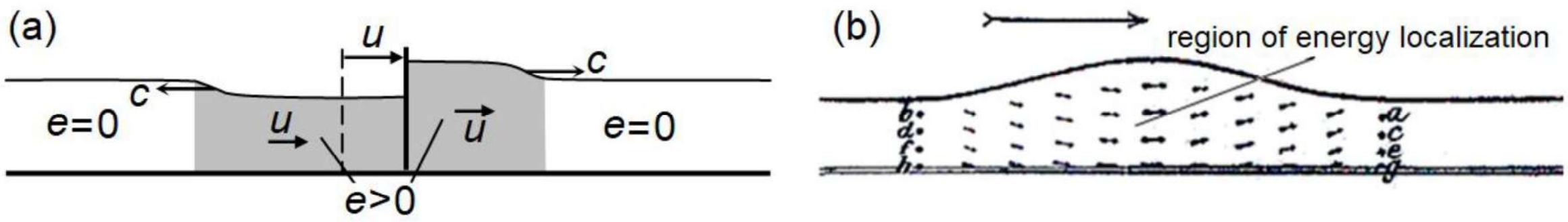

Fig. 2. Localization of mechanical energy in a fluid: a) near the source of motion; b) in a solitary wave based on Russell’s original drawing.

The localization of energy in a solitary wave is clearly illustrated by Russell's experiments. He observed that, at every instant, the fluid motion was confined to a finite mass of water extending from the free surface to the channel bottom and bounded in the direction of propagation by the length of the surface disturbance (Fig.2b). The experimental observations therefore suggest that the solitary wave should be associated with the entire region of fluid motion rather than with the wave hump alone. It is therefore natural to associate the solitary wave with the entire moving water volume rather than with the wave hump alone. From this point of view, a solitary wave represents the propagation of a finite amount of localized energy. The existence of a stable solitary wave is consistent with the conservation of this localized energy as it propagates with the wave. Accordingly, the fluid motion is interpreted as a manifestation of the propagation of localized mechanical energy.

## 3. Structure of the solitary wave

To describe the structure of the solitary wave, it is convenient to begin with the structure of the energy flux.

Consider a wavemaker generating a sequence of solitary waves in a channel (Fig.3a). At any instant, the fluid motion is confined to the water regions occupied by the propagating solitary waves. If each solitary wave transports all of its localized energy the regions of fluid motion are separated by regions of quiescent water, where the energy density is zero at that instant. As the time interval between the generation of successive solitary waves decreases, the quiescent regions become progressively shorter. In the limiting case of continuous wavemaker motion, the individual solitary waves merge into a single long wave, in which the fluid motion takes the form of a current (Fig.3b). The discrete portions of localized energy then form a continuous energy flux. Conversely, the continuous wave may therefore be represented as a sequence of elementary wave elements, hereafter referred to simply as wave elements (Fig.3c), while the energy flux may be interpreted as a sequence of the corresponding elementary energy portions, in the same way as is commonly done in acoustics.

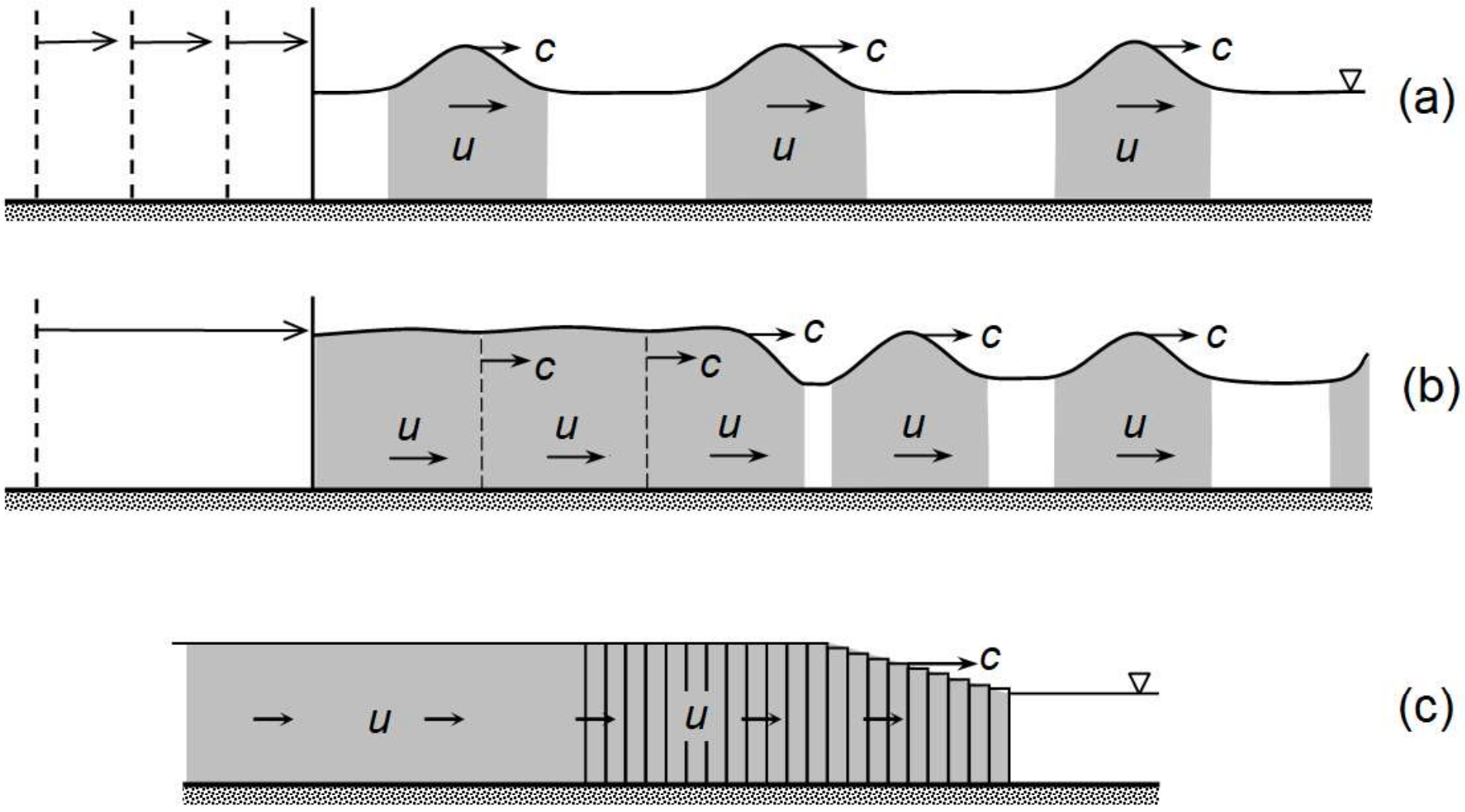

Fig. 3. Evolution of energy transport in a fluid: (a) transport of discrete energy packets by solitary wave pulses; (b) merging of the packets into a continuous energy flux; (c) representation of the continuous energy flux by wave elements associated with successive surface elevations.

The solitary wave can now be interpreted in the same manner. Its localized energy $E$ is regarded as being distributed among a sequence of wave elements.

## 4. Energy and momentum of wave elements and the solitary wave

Consider a semi-infinite horizontal channel of rectangular cross-section and constant width $B$. One end of the channel is closed by a plane vertical wavemaker. A constant force is applied to the wavemaker to maintain the water in a state of stable equilibrium. Under these conditions, the mechanical energy of the system is taken to be zero. The wavemaker is then displaced by an additional external force $F$, which performs work on the water. This work generates the localized mechanical energy that ultimately forms the solitary wave.

## *4.1 Momentum*

According to the adopted mechanism of wave generation and propagation, the mechanical energy supplied by the wavemaker propagates along the channel as a travelling wave, while in the water volume immediately adjacent to the wavemaker the localized mechanical energy is continuously generated. During each elementary time interval $\mathrm{d}t$, a new wave element is generated in this region (Fig. 4). If the wavemaker moves with velocity $u$, the momentum transferred to the water is $\mathrm{d}P=\rho u \cdot \mathrm{d}W$, where $\mathrm{d}W$ is the volume of the wave element. Because of the impermeability boundary condition at the wavemaker surface, the normal fluid velocity is equal to the wavemaker velocity. Therefore, both velocities are denoted by $u$.

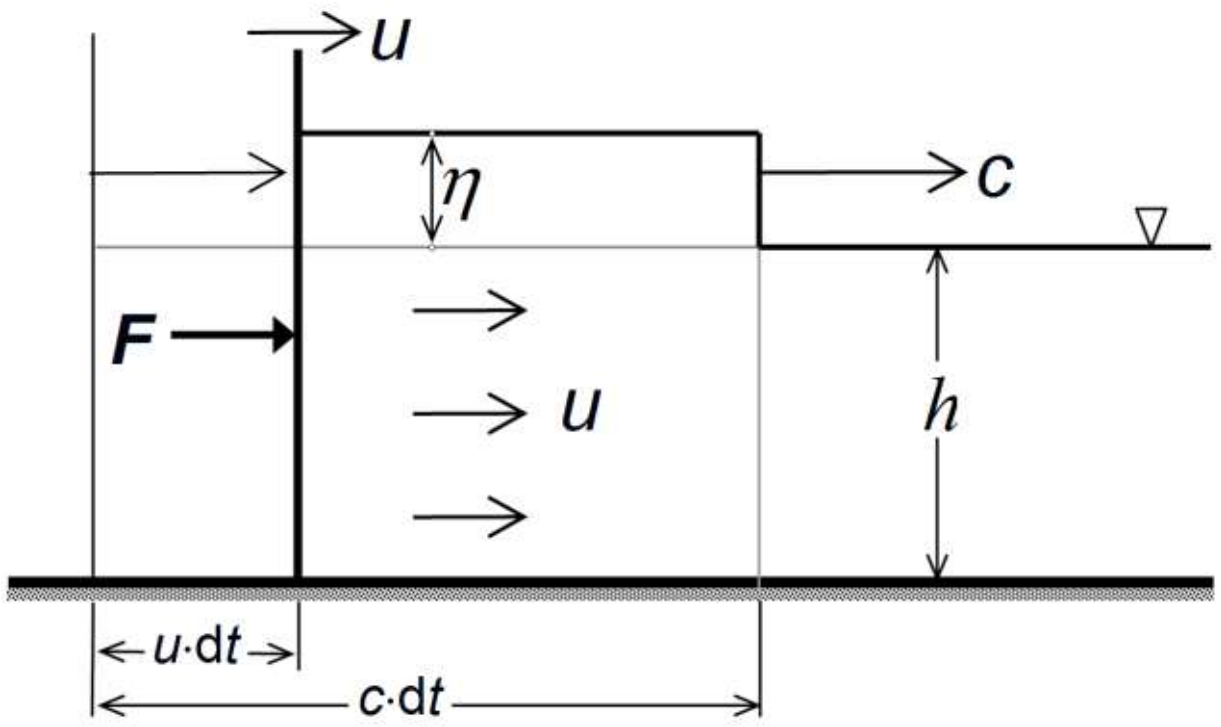

Fig. 4. Formation of a wave element

Since the fluid is assumed to be incompressible, the volume of an wave element $\mathrm{d}W=(h+\eta)B(c-u)\cdot \mathrm{d}t$ is equal to the volume $hBc\cdot \mathrm{d}t$, occupied by the same mass of fluid in the undisturbed state, as shown in Fig. 4.

At the instant of wave generation, the impermeability boundary condition at the wavemaker surface causes the water to acquire a uniform horizontal velocity over the entire cross-section. During the subsequent free propagation of the wave, this velocity distribution remains unchanged. This behaviour was directly observed by Russell (Fig. 5): "… floating spherules arranged in repose in one vertical plane at right angles to the direction of transmission, … remain in the same plane during transmission and repose in the same place after transmission".

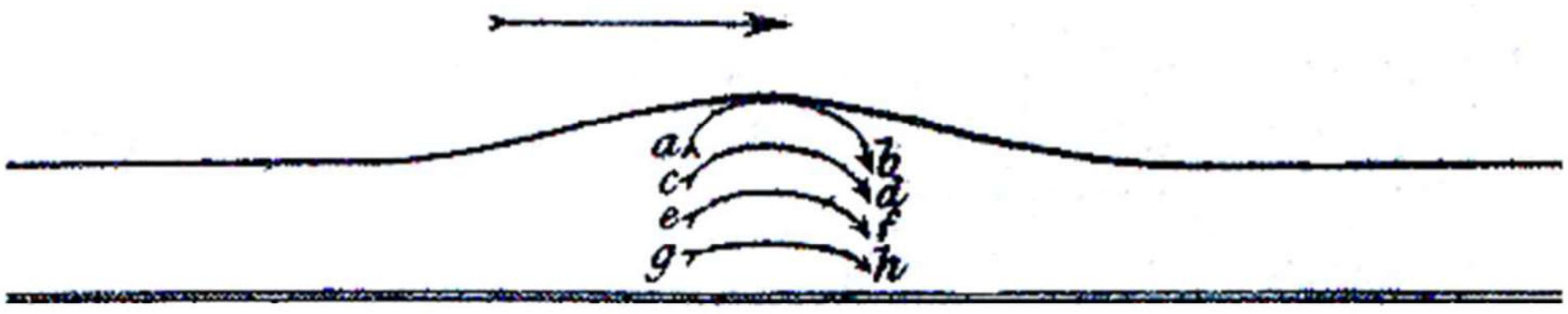

Fig. 5. Particles floating at different depths move at the same horizontal velocity (reproduced from original Russell's drawing)

Since the velocity distribution of each wave element remains unchanged during propagation, its momentum is also conserved. The momentum of the solitary wave is therefore given by

$$P = \rho h B \int_{-l/2}^{l/2} u \mathrm{d}x, \tag{4}$$

## *4.2 Kinetic energy*

The force responsible for the formation of any wave element and the corresponding increase in the fluid momentum is determined from the rate of change of momentum according to Newton's second law:

$$F = \frac{\mathrm{d}P}{\mathrm{d}t} = \rho u c \cdot hB, \tag{5}$$

where $hB$ is the cross-sectional area of the undisturbed fluid in the channel. The energy transferred to the fluid is equal to the work performed by the force during the time interval $\mathrm{d}t$, i.e.,

$$Fu \cdot \mathrm{d}t = \rho u^2 chB \cdot \mathrm{d}t. \tag{6}$$

Therefore, the energy of an wave element is

$$\mathrm{d}E = \rho u^2 \mathrm{d}W, \tag{7}$$

where $\rho u^2$ is the volumetric energy density. This result coincides with the classical expression for the energy density of acoustic waves (Landau and Lifshitz 1987). Accordingly, it is also equal to twice the kinetic energy density.

Although the deformation of the fluid volume inevitably generates a vertical velocity component, the kinetic energy of a wave element is evaluated here only from the horizontal velocity component, in contrast to the formulation adopted by Longuet-Higgins, i.e.,

$$\mathrm{d}K = \frac{1}{2}\rho u^2 \cdot \mathrm{d}W . \tag{8}$$

The vertical velocity component produces the deformation of the fluid volume and the associated elevation of the free surface. It is therefore accounted for through the potential energy of the deformed fluid volume. Including it additionally as kinetic energy would amount to counting the same energy twice.

The kinetic energy of the solitary wave can therefore be expressed as

$$K = \rho h B \int\limits_{-l/2}^{l/2} \frac{1}{2} u^2 \mathrm{d}x . \tag{9}$$

### *4.3 Potential energy*

The potential energy associated with the deformation of the fluid volume is defined as the work that would be performed by the pressure forces as the fluid returns to its undisturbed state. The corresponding calculation procedure is described, for example, in (Sokolov 2024).

For a wave element extending from the free surface to the channel bottom, the potential energy depends on the channel geometry. For a rectangular channel, it is given by

$$\mathrm{d}U = \frac{1}{2}\rho g \frac{\eta^2}{(h+\eta)} \cdot \mathrm{d}W . \tag{10}$$

Therefore, the potential energy of the solitary wave, whose volume extends from the free surface to the channel bottom, is given by

$$U = \rho g h B \int\limits_{-l/2}^{l/2} \frac{1}{2} \frac{\eta^2}{h+\eta} \mathrm{d}x . \tag{11}$$

An interesting consequence of Eq.(10) is that the potential energy of the entire wave element is numerically equal to the gravitational potential energy of the corresponding disturbed fluid volume $\mathrm{d}W' = \eta B(c-u)\cdot \mathrm{d}t$ , so that

$$\mathrm{d}U = \frac{1}{2}\rho g \eta^2 \cdot \mathrm{d}W' . \tag{12}$$

Therefore, for a solitary wave of finite length $l$, the potential energy according to Eq.(11) may alternatively be written as

$$U = \rho B \int_{-l/2}^{l/2} \frac{1}{2} g \eta^2 \cdot \mathrm{d}x . \tag{13}$$

This expression is closely related to Eq.(3) of Longuet-Higgins if the potential energy is written in its complete form. Provided that the asymptotic profile $\eta = f(x)$ is a sufficiently accurate approximation to the actual finite profile $\eta = \varphi(x)$, the potential energies given by Eq.(3) and Eq.(13) are expected to be in close agreement.

Care should be taken, however, when interpreting the expressions for the potential energy. In Eq.(11), the potential energy refers to the entire fluid volume extending from the free surface to the channel bottom, whereas in Eq.(13) it refers only to the disturbed fluid volume. Consequently, if the potential energy is expressed in a specific form, for example as a volumetric energy density, its value obtained from Eq.(11) will be substantially smaller than that obtained from Eq.(13). This difference arises because the same amount of potential energy is referred to different fluid volumes. This is unimportant for the total potential energy, but becomes essential when specific energy quantities are considered.

Comparison of Eqs.(7) and (8) shows that the kinetic energy of a wave element is exactly one-half of its total energy. The remaining half is, therefore, the potential energy associated with the deformation of the fluid volume. Consequently, the kinetic and potential energy densities, $e_K$ and $e_U$, are equal. Together with the incompressibility condition, this equality leads directly to the well-known relationships between the geometric and kinematic parameters of waves, namely Russell's formula

$$c = \sqrt{g(h + \eta)} \tag{14}$$

and a form of Comoy's formula (Comoy 1881)

$$u = \eta \sqrt{\frac{g}{h + \eta}} . \tag{15}$$

Although originally derived for tidal currents, the emergence of a form of Comoy's formula in the present analysis suggests that its applicability extends beyond tidal-current problems.

Accordingly, the momentum and total energy of the solitary wave may be written as

$$P = \rho B \int_{-l/2}^{l/2} \eta \sqrt{\frac{g}{h + \eta}} \cdot \mathrm{d}x \tag{16}$$

$$E = \rho g h B \int_{-l/2}^{l/2} \frac{\eta^2}{h + \eta} \mathrm{d}x . \tag{17}$$

## 5. Conclusion

1. A method for evaluating the momentum and energy of a solitary wave has been developed based on the work required for its generation and on the concept of energy localization in a fluid. Within this framework, the solitary wave is treated as a finite quantity of localized energy propagating together with the wave.

2. Consistent expressions have been derived for the momentum, kinetic energy, potential energy, and total energy of a solitary wave. In contrast to the formulation of Longuet-Higgins, all quantities are obtained for the same physical volume of fluid associated with the wave.

3. It has been shown that the potential energy admits two equivalent representations: one referring to the entire wave volume extending from the free surface to the channel bottom, and the other to the disturbed fluid volume alone. The equivalence of these representations explains the close agreement with the corresponding expression of Longuet-Higgins, while emphasizing the importance of distinguishing the reference fluid volume when specific energy quantities are considered.

4. The analysis shows that the kinetic and potential energies of a wave element are equal. Together with the incompressibility condition, this result directly leads to Russell's formula and a form of Comoy's formula, demonstrating the internal consistency of the proposed approach.

5. The resulting expressions for the momentum and total energy provide an alternative physical interpretation of the solitary wave and may serve as a basis for further development of analytical methods for wave problems in channels of different cross-sectional geometry.

6. The classical analysis by Longuet-Higgins remains a fundamental contribution to the theory of solitary waves. The present work does not revise its mathematical framework but proposes a different physical interpretation of the wave domain, from which revised expressions for momentum and energy follow naturally.